\documentclass[amsmath,amssymb,aps,prl,twocolumn,10pt,superscriptaddress]{revtex4-2}

\usepackage{graphicx} % Required for inserting images
\usepackage{hyperref}
\usepackage{xcolor}
\usepackage{bm}
\usepackage{comment}
\usepackage{lipsum}

\begin{document}

\title{The diffraction of laser pulses is inherently mediated by space-time vortices}

\author{Marcos G. Barriopedro}
\email{marcos.garcia.barriopedro@ulb.be}
\author{Spencer W. Jolly}
\email{spencer.jolly@ulb.be}
\affiliation{Service OPERA-Photonique, Université libre de Bruxelles (ULB), Brussels, Belgium}
\date{\today}

\begin{abstract}
Spatiotemporal optical vortices (STOVs) are phase singularities that live in the space-time plane of a light pulse. Until now, they have been produced by imposed space-time couplings, such as tilt, chirp or nonlinear effects. Here we show that the chromatic nature of diffraction induces STOVs in ultrashort pulses with no imposed spatiotemporal coupling. Using an analytical approximation of the focal field, we identify the singularities and their charges from the spatial structure of the pupil. We then show that the topology can be tailored to produce high-order topological charges, and space-time links and knots. 
\end{abstract}

\maketitle

Owing to their topological properties and their ability to carry orbital angular momentum, optical vortices have been extensively studied over the past decades \cite{allen92, Shen19, Curtis03}, leading to a wide range of applications in fields such as laser-matter interaction and manipulation \cite{tao05, cojoc05, lopez23}, information storage and transmission \cite{celechovsky07}, quantum entanglement \cite{dambrosio16}, among others. Under the same idea, a more sophisticated structure are the space-time optical vortices (STOVs), a recently developed optical vortex where the phase rotation occurs in the space-time plane, around an instantaneous phase singularity~\cite{sukhorukov05,jhajj16,chong20,porras23-1,bekshaev24}. Recent works have shown that STOVs can be linked to beams that are tilted in frequency-space~\cite{porras25-1}, and that the act of propagation or diffraction inherently turns a beam that is tilted in time into a STOV~\cite{porras24-1}. Also, spatial chirp (SC)~\cite{gu04}, the more general result of focusing a simply tilted beam, has recently been shown to inherently produce space-time vortex structures in a number of configurations where analytical solutions could be found~\cite{porras23-3,jolly24-1,porras25-2,jolly26-1}. On the other hand, besides being generated through imposed spatiotemporal couplings, STOVs can also arise in nonlinear propagation, as in self-focusing, which can be seen as mediated by toroidal STOV perturbations~\cite{leM24}, and such toroidal STOVs have been studied and generated in their own right~\cite{ziolkowski89,hellwarth96,zdagkas20,wanC22,zdagkas22,wangR25}. 

In this work, we show that for light pulses of any duration whose spatial structure contains off-axis intensity zeros, the chromatic nature of diffraction itself induces STOVs at these zeros without requiring any imposed space-time coupling or nonlinear optical effects. We will further show that the nature and topology of said STOVs can be tailored by tuning the purely spatial profile at the input pupil, producing space-time links and knots of a new variety.

We are interested in ultrashort laser pulses, where the spectral amplitude is represented by a power-exponential function~\cite{caron99} and defined purely for $\omega>0$

\begin{equation}
S(\omega)=\left(\frac{s}{\omega_0}\right)^{(s+1)}\frac{\omega^s e^{-s\omega/\omega_0}}{\Gamma(s+1)}.
\label{eq:poisson}
\end{equation}

\noindent The $S(\omega)$ spectral amplitude is more rigorous than the more commonly used Gaussian envelope since it has no DC component regardless of the spectral bandwidth ($S(0)=0\,\forall\,s,\omega_0$), and conveniently as $s\gg10$ it will approach a Gaussian envelope. The complex temporal field associated with this spectral amplitude is a power-law function $1/(1+i\omega_0t/s)^{(s+1)}$, which approaches a Gaussian temporal envelope oscillating at $\omega_0$ when $s$ is large. The most illuminating experiments with such a broad spectrum have been performed with terahertz pulses~\cite{feng98,hine21}, but our work will be valid for any frequency range.

Such a pulse spectrum has been instrumental in studying the nuanced effects of propagation on few-cycle Gaussian~\cite{porras02,porras09,hoff17-1,hanus23} and Hermite- and Laguerre-Gaussian pulses~\cite{feng01-2}, and more recently, the same spectrum has showed the effects on optical vortices and the associated physical limits to vortices that are so tightly localized in time~\cite{porras19-1,porras19-2,porras20-1}. However, these past works have neglected a few subtleties: 1) the easiest case to solve analytically (Porras factor $g_0=0$) has inherent space-time couplings both at the input pupil and at the focal plane and therefore doesn't represent an easily realizable field; 2) the emphasized cases of the Gaussian beam and pure vortical beams are actually the few cases that do not have the emergent topological structures that we will show here; and 3) The once studied Hermite- and Laguerre-Gaussian beams did not at the time investigate the phase properties with any detail~\cite{feng01-2}.

\begin{figure*}[t]
    \centering
    \includegraphics[width=1\linewidth]{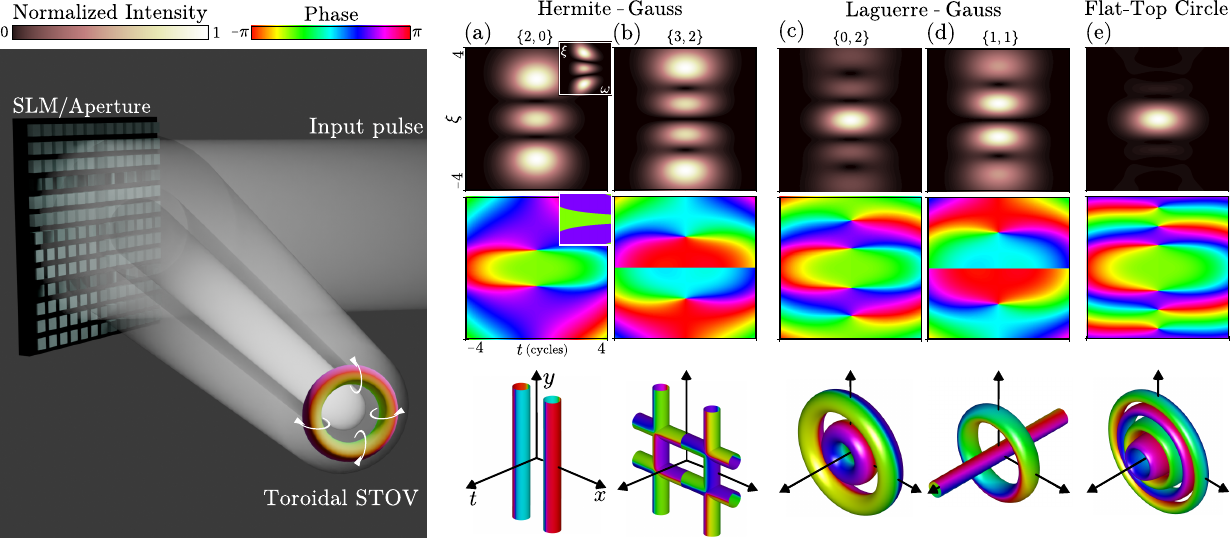}
    \caption{We are studying the space-time fields at the focus for beams that initially have no space-time coupling but may be structured in space (left). Spatiotemporal intensity and phase profiles at the focus for a Hermite-Gauss with (a) $\{m,n\} = \{2,0\}$ and (b) $\{m,n\} = \{3,2\}$; for a Laguerre-Gauss with (c) $\{\ell,p\} = \{0,2\}$ and (d) $\{\ell,p\} = \{1,1\}$; and for (e) a circular flat-top illumination with a size of $3w_i$ at the lens. The upper row plots the intensity, the middle row plots the phase with the carrier oscillations removed, and the bottom row visualizes the STOV phase circulations on isosurfaces around the singularities. For all cases $s = 50$ (1.8 cycles).}
    \label{fig: FIG1}
\end{figure*}

We can consider a separable pulsed beam with the spectral amplitude $S(\omega)$ and spatial amplitude $A(\mathbf{r}')$ at a single plane, but as is well known, the propagation of an arbitrary spatial profile---even a Gaussian---will not remain separable due to the inherent chromatic nature of diffraction. Mathematically, we can study the spatiotemporal diffraction coupling using the frequency-dependent Fresnel integral

\begin{multline}
    E(\mathbf{r},t,z) = \int_0^{\infty} \frac{\omega e^{i\omega(z/c-t)}}{2\pi i c z}
    \\
    \int_{\mathbf{r}'}A(\mathbf{r}')S(\omega)e^{i\frac{\omega}{\omega_0}\Phi(\mathbf{r}')}\,
    e^{\,i\frac{\omega}{2cz}\left[(x-x')^2+(y-y')^2\right]}\,
    \,d\mathbf{r}'\,d\omega
    \label{eq:fresnel}
\end{multline}

\noindent where $\mathbf{r}'$ is the input pupil plane and $\mathbf{r}$ is the observation plane. The phase $\Phi(\mathbf{r}')$ is that imparted by a focusing or shaping optic. This relation, however fundamental and widely used, will be shown to produce emergent topological space-time structures even with the non-space-time-coupled input pulsed beam. Although the frequency-dependent Fresnel diffraction integral does not have known analytical solutions (see Appendix~A), we can easily integrate it numerically and will return to analytical approximations later.

When the input is focused with an ideal parabolic lens of focal length $f$, i.e. with phase $\Phi=-\frac{\omega_0 r'^2}{2cf}$, we can show that a number of structured but separable input profiles directly produce space-time vortices of different symmetries. In particular, any illumination that produces intensity zeros in the transverse plane away from the optical axis will ultimately give rise to STOVs. This is because each frequency component of the pulse acquires a different width as it propagates, which introduces a tilt in the initially flat singularity line as it propagates. And, as is well known, a tilted line singularity in the spatiospectral domain corresponds to a single point singularity in space-time, around which the phase circulates~\cite{porras25-1}.

At the waist, we see that Hermite-Gaussian beams of order two or greater produce standard space-time vortices, i.e. vortices in one space-time plane whose singularities extend infinitely in the other transverse dimension (Fig.~\ref{fig: FIG1}(a), where the tilted spatiospectral profile can be seen in the insets). We normalize the focal plane coordinates to the focused beam size at the central frequency $w_{00}=2cf/\omega_0 w_i$ such that $\{\xi,\eta,\rho\}=\{x,y,r\}/w_{00}$, and to the number of optical cycles $2\pi/\omega_0$. The central singularity does not form a STOV if it is odd-ordered in either axis of symmetry. However, this applies for both $x$ and $y$ when the beam is of order two or greater in that axis, such that STOVs can be made simultaneously in two different space-time planes, and even cross at points (Fig.~\ref{fig: FIG1}(b)).

With Laguerre-Gaussian illumination, STOVs are generated in an analogous way in the $r-t$ plane. But since they apply for all rotations around the optical axis, they are actually toroidal STOVs, often called spatiotemporal vortex rings (Fig.~\ref{fig: FIG1}(c)). When $\ell\neq0$ there is still the central singularity with purely vortical character, but the azimuthal phase is super-imposed on the off-axis toroidal STOVs such that the phase now forms a spiral (Fig.~\ref{fig: FIG1}(d)).

Finally, an even more simple case, is that of a beam with discontinuous or sharp boundaries. A uniform illumination is known to create a series of diffraction rings at the focus, which correspond to the Bessel function. Now, in our framework, each of the zeroes between these rings hosts toroidal STOVs in the same way as for the Laguerre-Gaussian illuminations, seen in Fig.~\ref{fig: FIG1}(e). With a perfectly circular and discontinuous illumination, there are rigorously infinite such toroidal STOVs. Recent work showed that the combination of temporal shaping and diffraction can produce toroidal STOVs~\cite{zhou2026spatiotemporalvortexringsinduced}, but here we have shown that temporal shaping is not necessary, and that it also occurs for transmissive apertures rather than for sharp obstacles. Note that, contrary to the Hermite- and Laguerre-Gaussian illuminations, at the input there are no singularities showing that a singular illumination is not necessary for STOV creation in this way.

\begin{figure}
    \centering
    \includegraphics[width=1\linewidth]{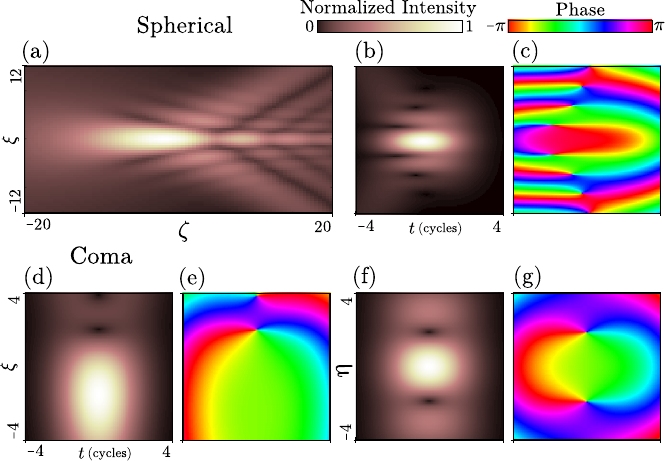}
    \caption{(a) Time-integrated intensity profile in the $(x,z)$ plane of a Gaussian illumination focalized with spherical aberration $\sigma=10$. Spatiotemporal (b) intensity and (c) phase of this illumination at $z = f$ ($\zeta=0$). The field when focalized with the comatic aberration (d--g) $\gamma=1$ showing intensity and phase in the $x-t'$ and $y-t'$ planes. $s = 50$ (1.8 cycles).}
    \label{fig: FIG2}
\end{figure}

The last simple case we will consider does not involve the amplitude, but rather considers phase aberrations, i.e., any additional part of the phase $\Phi$ that is non-quadratic. This can be either inherent to an imperfect (but still achromatic) lens, designed for a static lens with special properties~\cite{mcleod54,smartsev19,oubrerie22}, or be shaped explicitly and flexibly with a deformable mirror or spatial light modulator. In this case, the amplitude profile can remain Gaussian or otherwise, but we will keep a Gaussian amplitude to isolate the effect of the phase aberrations. For spherical aberration, there is a phase imprinted of the form $\Phi(r') = -\frac{\omega_0\, r'^2}{2cf}+\sigma \left[\left(r'/w_i\right)^4 - \left(r'/w_i\right)^2\right]$. In the continuous wave regime, the focal region is extended beyond the standard rules of Gaussian propagation, and there are ring singularities in the transverse plane throughout said focal region. Once again, in this ultrashort pulsed context, those rings host toroidal STOVs. We can see the evolution along $z$ in Fig.~\ref{fig: FIG2}(a) using the normalized $\zeta=(z-f)/z_{R0}$ ($z_{R0}=\omega_0w_{00}^2/2c=2cf^2/\omega_0w_i^2$ is the Rayleigh range of the focused light) and the space-time intensity and phase at a single plane in Fig.~\ref{fig: FIG2}(b--c) showing STOV behavior.

The comatic aberration, a phase of the form $\gamma((r'/w_i)^2-2/3)(x'/w_i)$, is known as well to produce interference fringes in the focal plane, but only in one part of the half plane due to broken symmetry. We can see in Fig.~\ref{fig: FIG2}(d-e) this broken symmetry when comparing the $x-t'$ and $y-t'$ planes, with STOV singularities present only in one half-plane of $x$. In terms of angular momentum considerations, which have been a point of significant discussion~\cite{bliokh21,hancock21-2,porras23-2,porras24-2,tripathi25,gadeyne25}, the case of comatic aberration may have special properties due to the induced asymmetry, but we leave such considerations for future work as the angular momentum content of ultrashort pulsed STOVs is still itself a topic of current research~\cite{porras2026propagationfewcyclespatiotemporaloptical}.

Although these results so far are unique and illuminating, the use of a multidimensional numerical integral makes it difficult to understand the deeper behavior. Using an approximation within the Fresnel integral (see Appendix~B) we can show that at the focus ($z=f$, or $\zeta=0$) the electric field is approximately a space-time scaled version of the expected continuous wave spatial profile at the focus $A(\bm\rho)$

\begin{equation}
    E(\bm\rho,t,f) \propto \frac{A(\Lambda_0\bm\rho)}{(1+i\omega_0t'/s)^{(s+2)}},
\end{equation}

\noindent where $\Lambda_0 = \frac{(s+2)}{(s+i\omega_0t')}$ is the space-time scaling and $t' = t-\frac{z}{c}-\frac{r^2}{2cz}$ (the last term of which can generally be ignored by the Debye approximation). We notice in the denominator a similar power law temporal profile as the pure temporal profile, differing in order by one. For the Gaussian beam this solution is still significant because it contains an analytical approximation for the space-time fields of the $g_0=1$ situation~\cite{porras09}, but beyond the interest in the spatially-varying phase, duration, and central frequency, there are no emergent properties. With our approximate scaled solution at the waist we can explicitly show why for any non-Gaussian input beam space-time vortices emerge. Importantly, although the approximation that produces this scaled version is increasingly less accurate at large $\rho$, the singularity positions and their nature are retained when compared to the precise numerical integral.

For example, for a Laguerre-Gaussian beam illumination of order $\{\ell,p\}$ the field at the focal plane is approximately

\begin{equation}
    E_{\ell,p}(\rho,\varphi,t)\,\propto\,\frac{
    (\Lambda_0\rho)^{|\ell|} \, e^{i\ell\varphi}e^{-\Lambda_0^2\rho^2} \, L_p^{|\ell|}\left(2\Lambda_0^2\rho^2\right)}{(1+i\omega_0t'/s)^{(s+2)}}.
\end{equation}

\noindent For a constant circle illumination from 0 to 1 the field in the focal plane is approximately

\begin{equation}
    E_{\textrm{circ}}(\rho,t)\,\propto\,\frac{J_1\left(2\Lambda_0\rho\right)}{2\Lambda_0\rho(1+i\omega_0t'/s)^{(s+2)}}.
\end{equation}

\noindent These relatively simple equations faithfully recreate the behavior observed in Fig.~\ref{fig: FIG1}, which is produced with the exact numerical integral over the pupil plane and over frequency. This analytical representation allows us to look deeper at how these singularities are formed and how they may behave.

For all of the simple cases shown above involving the Hermite or Laguerre polynomials or the Bessel function, and even with the aberrations, the off-axis singularities are simple, i.e. linear in nature. Therefore, close to the singularities in the cylindrically-symmetric cases, the field can be approximated as a linear function

\begin{equation}
E\propto\frac{(\Lambda_0\rho - \delta_i)}{(1+i\omega_0t'/s)^{(s+2)}},\qquad\textrm{near}~\delta_i,
\label{eq:simple_singularity_1}
\end{equation}

\noindent for the zeros $\delta_i$ of the relevant polynomial or function. Since we know the space-time scaling $\Lambda_0$ then we know how the function looks close to the singularity in space and time:

\begin{equation}
E\propto\frac{\left[\rho - \frac{\delta_is}{s+2}\right] - i\left[\frac{\delta_i\omega_0}{s+2}t'\right]}{(1+i\omega_0t'/s)^{(s+3)}}.
\label{eq:simple_singularity_2}
\end{equation}

\noindent This is a unity charge space-time vortex centered at $\{\rho,t'\}=\{\delta_is/(s+2),0\}$. The zero in space will trend to $\delta_i$ as the duration is longer (large $s$), which is intuitive because the sheared spectrum will be symmetric around the central frequency. Note that the sign of phase circulation is always the same when viewed from the optical axis, since the chromatic nature of propagation and diffraction will always lead to lower frequencies having a larger size.

We can also see that, in order to make the STOV more closed, with a uniform phase circulation and intensity profile around it, the multiplicative factor $\delta_i/(s+2)$ should be closer to one. This occurs either when $s$ becomes smaller (shorter duration) or when $\delta_i$ becomes larger (a singularity further from the axis). We can see hints of this in Fig.~\ref{fig: FIG1} where the STOVs further from the axis have more intensity around them in time. Note finally that these arguments are just as valid for a Gaussian spectral width~\cite{jolly26-3}, and rigorously, these singularities will always be STOVs even for longer temporal durations, only with less intensity around them in the temporal domain in that case.

So far, we have presented STOVs with different symmetries, distributions, and physical origins, but nevertheless, always of unitary charge. Using the same intuition that we have from the analysis of the linear zeros, we can use more complicated but still space-time-separable illuminations of different types to create space-time vortices, including toroidal ones, with a high-order charge. We will focus on cases that are radially-symmetric, where we modulate the transverse profile of the illumination such that at the focus the singularity is quadratic, and the space-time scaling factor $\Lambda_0$ means that this quadratic singularity hosts a STOV of charge two.

The first possibility to create a quadratic singularity is a sum of purely radial ($\ell=0$) Laguerre-Gaussian beams of order 1 and 2. If the two different beams have different sizes and are properly weighted, then there are sufficient free parameters to set both the intensity and its derivative to zero in the focal plane. Although this realizes the desired quadratic singularity, the required input intensity profile is generally highly complex and difficult to generate experimentally.

\begin{figure}
    \centering
    \includegraphics[width=0.75\linewidth]{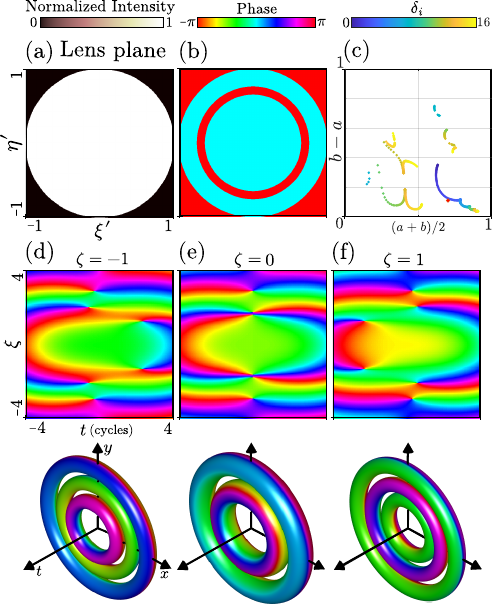}
    \caption{Spatial (a) intensity and (b) phase profile of a flat top illumination and a binary phase plate with $a = 0.649053$ and $b = 0.758038$, a single case of many possible solutions shown in (c) denoted by the red dot. Spatiotemporal phase of this illumination when propagated to (d) one Rayleigh length before the focus $\left(\zeta = -1\right)$, (e) the focus $\left(\zeta = 0\right)$, and (f) one Rayleigh length after the focus $\left(\zeta = 1\right)$. $s = 50$ (1.8 cycles).}
    \label{fig: FIG3}
\end{figure}

A simpler route is a flat-top illumination of finite aperture with a $\pi$-phase zone ring at the input pupil, i.e. a simple binary phase mask. The focal field is then

\begin{equation}
    E_{\textrm{bin}}(\rho,t)\,\propto\,\frac{J_1\left(2\Lambda_0\rho\right)-2bJ_1\left(2b\Lambda_0\rho\right)+2aJ_1\left(2a\Lambda_0\rho\right)}{2\Lambda_0\rho\left(1+i\omega_0t'/s\right)^{s+2}},
    \label{eq:quadratic_binary}
\end{equation}

\noindent where $a$ and $b$ represent the inner and outer radii normalized to the size of the input illumination. An example is represented in Fig.~\ref{fig: FIG3}(a--b) for a combination of the parameters $\{a,b\}$ to generate a topological charge of two just at the focal plane, resulting from the rigorous numerical integral. In fact there are numerous combinations of $\{a,b\}$ that produce the same effect at different radii, shown in Fig.~\ref{fig: FIG3}(c). We also show how these singularities separate in space and time away from the focal plane in Fig.~\ref{fig: FIG3}(d--f). As we move out of the focus, the topological charge splits into unit singularities that evolve in space and time. It is likely also possible with more complex aberrations on a purely Gaussian input beam, an extension of the results shown in Fig.~\ref{fig: FIG2}.

\begin{figure}
    \centering
    \includegraphics[width=1\linewidth]{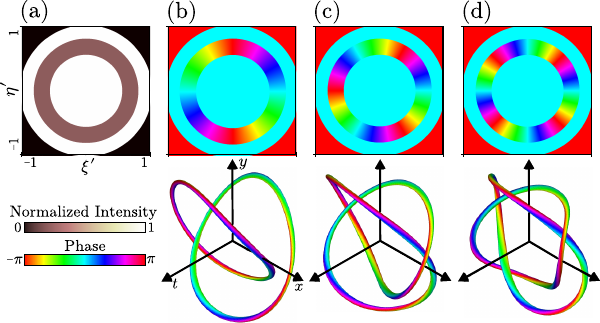}
    \caption{(a) Spatial intensity profile of the input illumination at the pupil, and phase of the input illumination at the pupil for (b)  $\ell = 2$, (c) $\ell = 3$, and (d) $\ell = 4$ with the spatiotemporal phase around the generated knotted or linked singularity lines at the focal plane $(\zeta = 0)$ in the bottom row for each case. $a = 0.55$, $b = 0.795$, $\mathcal{P} = 0.2$, and $s = 50$ (1.8 cycles).}
    \label{fig: FIG4}
\end{figure}

With inspiration from work in non-paraxial focusing with monochromatic waves~\cite{berry01,leach04,leach05}, we can go even further towards topological structures of space-time singularities. We now replace the binary phase plate, with its $\pi$ jump between $a$ and $b$ as shown in Fig.~\ref{fig: FIG3}(b), with an azimuthally varying phase of topological charge $\ell$ in the annulus, which slightly attenuates the intensity. The field at the focus then reads
\begin{align}
\begin{split}
    &E_{\textrm{bin-vor}}(\rho,\varphi,t)\,\propto\,\frac{J_1\left(2\Lambda_0\rho\right)-bJ_1\left(2b\Lambda_0\rho\right)+aJ_1\left(2a\Lambda_0\rho\right)}{2\Lambda_0\rho\left(1+i\omega_0t'/s\right)^{s+2}}
    \\
    &\qquad + \frac{(-i)^{\ell}}{\left(1+i\omega_0t'/s\right)^{s+2}}\,e^{i\ell\varphi}V(\rho,t')
\end{split}
\label{eq:binary_charged_annulus}
\end{align}
where $V(\rho,t')=\mathcal{P}\int_a^b J_\ell\left(2\Lambda_0\rho\rho'\right)\rho'\,d\rho'$, $\mathcal{P}$ is the attenuation factor, and the integral has no analytical solution. The first term is similar to the binary-phase-plate field, but now it is as if the annulus is dark instead of carrying a $\pi$ phase shift, and the attenuated vortex illumination of the second term fills it.

Considering only the first term, we can tune $\{a,b\}$ to make the field vanish to second order at $\delta_i$ in the same manner as before, where now with the vortex term the field is approximately

\begin{align}
\begin{split}
&E\propto \mathcal{C}_i\frac{\left[\left(\rho - \frac{\delta_is}{s+2}\right) - i\left(\frac{\delta_i\omega_0}{s+2}t'\right)\right]^2}{(1+i\omega_0 t'/s)^{(s+4)}}
\\
&+\frac{(-i)^{\ell}}{\left(1+i\omega_0t'/s\right)^{s+2}}V(\rho,t')\,e^{i\ell\varphi},\qquad\textrm{near}~\rho=\delta_is/(s+2),
\end{split}
\end{align}
where $\mathcal{C}_i$ is set by the second derivative of the intensity mask profile at $\delta_i$. The vortex term acts as an azimuthally rotating perturbation, so it splits the double zero into two simple zeros whose separation depends on $\varphi$. Setting the total field to zero and multiplying by $(1+i\omega_0t'/s)^{s+2}$ gives

\begin{align}
\begin{split}
    &\left(\rho-\frac{\delta_is}{s+2}\right)-i\frac{\delta_i\omega_0}{s+2}t'
    =\\
    &\pm\left(1+i\frac{\omega_0t'}{s}\right)\sqrt{-\frac{(-i)^{\ell}V(\delta_i,t)}{\mathcal{C}_i}}\;e^{i\ell\varphi/2}.
\end{split}
\label{eq:split_zeros}
\end{align}
The two solutions are the two simple zeros into which the double zero splits. Their separation is set by $|V|/|\mathcal{C}_i|$, and as $\varphi$ goes around the vortex, they rotate as $e^{i\ell\varphi/2}$. For even $\ell$, each branch is single valued and closes on itself, giving two separate curves; a two-component Hopf link $T(2,\ell)$, as the examples plotted in Fig. \ref{fig: FIG4}(b) for $\ell = 2$ and \ref{fig: FIG4}(d) for $\ell = 4$, results of the exact numerical integral. For odd $\ell$, the two branches exchange after one full turn, so they join into a single closed curve, a knot $T(2,\ell)$, as shown in Fig. \ref{fig: FIG4}(c) for $\ell = 3$ (trefoil). These links and knots are engendered purely by propagation with a spatially-shaped beam at the input pupil and do not require any space-time shaping as in recent works~\cite{zhouY26}, nor any complex topological structure at the input pupil. Importantly, these topological structures are woven in space-time at a single physical plane in propagation. Note that this can also be done by a superposition of vortical Laguerre-Gaussian beams with different sizes, or likely even by pure phase aberrations, but that would once again require much more complex shaping at the input pupil.

In conclusion, we have shown that space-time vortices arise naturally from the spectral properties of diffraction in the off-axis dark zones, without requiring an initial space-time coupling, nor necessarily any zeros at the input pupil, but developing off-axis zeros in the transverse plane upon propagation. Although they typically carry a unitary topological charge, we have also found that tailoring the pupil's intensity profile or phase enables the generation of higher-order space-time vortices, as well as space-time links and knots, simply by adding an azimuthally varying perturbation. A natural next step is the realization of such masks with phase plates or a spatial light modulator, which would make it possible to measure these spatiotemporal topologies experimentally. Also, because the present treatment is scalar, a vectorial extension would be of interest for studying the polarization topology that these space-time singularities may induce. Lastly, of course, the investigation of physical systems or information encoding mechanisms that can harness these new forms of singular optics is paramount.\\~\\

\textit{Acknowledgments}---The authors would like to thank Miguel A. Porras for helpful discussions. This work has received funding from the European Union’s Horizon Europe research and innovation programme under the Marie Skłodowska-Curie Actions Doctoral Networks grant agreement No 101226528 (HiPOVor).

\bibliographystyle{unsrt}
\bibliography{ToroidalSTOVs}

\clearpage

\appendix

\section{Appendix A: Analytical solutions at the focal plane doing the spatial integral first}

We normalize the input pupil to the input characteristic size such that $\{\xi',\eta',\rho'\}=\{x',y',r'\}/w_i$, and the focal plane coordinate to the focused beam size at the central frequency $w_{00}=2cf/\omega_0 w_i$ such that $\rho=r/w_{00}$. We also normalize and shift the longitudinal such that $\zeta=(z-f)/z_{R0}$, where $z_{R0}=\omega_0w_{00}^2/2c=2cf^2/\omega_0w_i^2$ is the Rayleigh range of the focused light, since we are interested in the behavior near to the focal plane. Although these spatial normalizations simplify almost every term, there is one remaining factor $C=w_{00}/w_i=z_{R0}/f=2cf/\omega_0w_i^2$ in the propagation term, which tends to be very small. Normalizing the frequency $\hat\omega=\omega/\omega_0$ can simplify even further the equation.

In doing all of these steps, and ignoring all constant multipliers, we can arrive at the expression for the space-time field of a few-cycle pulse that begins having no space-time nature and is focused with an achromatic focusing optic to the focal plane, i.e. a simplified version of Eq.~\ref{eq:fresnel}. Considering for simplicity a non-vortical ($\ell=0$) beam with cylindrical symmetry we have

\begin{align}
	\begin{split}
	&E(\rho,z,t)=\int_{0}^{\infty}\int_{0}^{\infty}\hat\omega^{s+1}e^{-\hat\omega(i\omega_0t^\prime+s)}\\
	&\times A(\rho^\prime)e^{-i\hat\omega \rho^{\prime 2}(\zeta/(1+C\zeta))}J_0\left(\frac{2\hat\omega\rho\rho^\prime}{1+C\zeta}\right)\rho^\prime\,d\rho^\prime\,d\hat\omega.
	\end{split}
\label{eq:integral}
\end{align}

\noindent The most instructive position is at $\zeta=0$ where

\begin{align}
	\begin{split}
	&E(\rho,t)=\\
	&\int_{0}^{\infty}\int_{0}^{\infty}\hat\omega^{s+1}e^{-\hat\omega(i\omega_0t+s)}A(\rho^\prime)J_0\left(2\hat\omega\rho\rho^\prime\right)\rho^\prime\,d\rho^\prime\,d\hat\omega.
	\end{split}
\label{eq:integral_zeq0}
\end{align}

\noindent In $t'$ we can ignore the constant phase due to propagation and make the Debye approximation to ignore the phase $\propto\rho^2$ that is generally small such that we are left with purely $t$ for simplicity. Note that it is tempting to consider the more common Gaussian spectrum, but the linear frequency term in the integral and the shift of the Gaussian to $x=1$ mean that the choice of the Gaussian spectrum does not produce any more accessible analytical solutions for any of the considered illuminations.

If the illumination is a Laguerre-Gaussian beam $A^\textrm{LG}=L_p(2\rho^{\prime 2})e^{-\rho^{\prime 2}}$, then the space-time field at the focus is, according to Eq.~\ref{eq:integral_zeq0} and Eq.~7.421.1 of Ref.~\cite{gradshteyn14}, the following

\begin{equation}
E^\textrm{LG}_p(\rho,t)=\int_{0}^{\infty}\hat\omega^{s+1}e^{-\hat\omega(i\omega_0t+s)}e^{-\rho^2 \hat\omega^2}L_p\left(2\rho^2 \hat\omega^2\right)\,d\hat\omega.
\end{equation}

\noindent This is consistent since it is essentially modeling a Laguerre-Gaussian beam where the beam size is inversely proportional to frequency at the focal plane. The integral can be evaluated analytically by representing the Laguerre polynomial in its sum form, and using Eq.~3.462.1 of Ref.~\cite{gradshteyn14} with the Parabolic cylinder function $D_\nu(\,)$. However, this solution becomes unwieldy due to the sum. Looking purely at the simplest case of $p=1$, the space-time field is

\begin{align}
	\begin{split}
	&E^\textrm{LG}_1(\rho,t)=\left(2\rho^2\right)^{-(s+2)/2}e^{\frac{(i\omega_0 t+s)^2}{8\rho^2}}\\
	&\times\left(D_{-(s+2)}\left(\frac{s+i\omega_0 t}{\sqrt{2}\rho}\right)-\frac{\Gamma(s+4)}{\Gamma(s+2)}D_{-(s+4)}\left(\frac{s+i\omega_0 t}{\sqrt{2}\rho}\right)\right).
	\end{split}
\end{align}

\noindent Thanks to symmetry, we can assume that the singularity occurs at $t=0$ such that radial position is determined by the difference of the two parabolic cylinder function of purely real argument.

If the illumination is uniform disk of radius 1, then the space-time field at the focus is, according to Eq.~\ref{eq:integral_zeq0} and Eq.~6.521.1 of Ref.~\cite{gradshteyn14}, the following

\begin{equation}
E^\textrm{circ}(\rho,t)=\frac{1}{\rho}\int_{0}^{\infty}\hat\omega^{s}e^{-\hat\omega(i\omega_0t+s)}J_1\left(2\rho \hat\omega\right)\,d\hat\omega.
\end{equation}

\noindent This can be evaluated analytically using Eq.~6.621.1 of Ref.~\cite{gradshteyn14} and the Hypergeometric function ${}_2F_1(\,)$

\begin{align}
	\begin{split}
	&E^\textrm{circ}(\rho,t)=\frac{1}{(s+i\omega_0 t)^{(s+2)}}\\
	&\times{}_2F_1\left(\frac{s+2}{2},\frac{s+3}{2};2;\frac{-4\rho^2}{(s+i\omega_0 t)^2}\right).
	\end{split}
\end{align}

\noindent The zeros of such a function are not generally known, since it does not have integer arguments and therefore does not simplify to a standard polynomial. If the pulse tends towards continuous wave, i.e. $s\rightarrow\infty$, then the profile at the focus approaches $J_1(2\rho)$ and the singularity is at the zero of the Bessel function. However, with moderate $s$ the situation is more complex. With symmetry again in mind we can assume that the zero is at $t=0$, meaning that the singularity occurs at the zero of the Hypergeometric function of a purely real argument.

These solutions may be of fundamental interest, but the functions are all based on complicated sums or integrals themselves, so they do not add significant functionality when compared to the numerical integral, and don't add significant intuition when compared to the approximation shown in the following appendix.

\section{Appendix B: Fresnel integral approximation for few-cycle pulses at the focus}

In this we will approximate the Fresnel integral for few-cycle pulses and produce a general equation that applies to any input spatial mode that does not have any space-time coupling.

We start with the assumed Poisson spectrum in Eq.~\ref{eq:poisson} and the general Fresnel integral in Eq.~\ref{eq:fresnel} for the case of focusing with a perfect lens. This is the most general and complete way to express a laser source spectra from large to few-cycle pulses and the true chromatic nature of diffraction and focusing. Using Eq.~3.381.4 from Ref.~\cite{gradshteyn14}, the frequency integral can actually be done first in closed form, leading to

\begin{equation}
    E(\mathbf{r},t,z) = \frac{\omega_0 (s+1)}{2\pi i c z s} \int_{\mathbf{r}'}A(\mathbf{r}')\left(1+iT\right)^{-(s+2)}d\mathbf{r}',
\end{equation}

\noindent where

\begin{multline}
    T
    = \frac{\omega_0 t}{s} + \frac{\omega_0 z}{sc} + \frac{r'^2}{2s c f/\omega_0}
    - \frac{\left(x-x'\right)^2+\left(y-y'\right)^2}{2s c z/\omega_0}
    \\
    = \frac{\omega_0 t}{s} - \frac{\omega_0 z}{sc}
    - \frac{r^2}{2s c z/\omega_0}
    - \frac{r'^2}{2s c /\omega_0}\left(\frac{1}{z}-\frac{1}{f}\right)
    + \frac{\mathbf{r}\cdot\mathbf{r}'}{s c z/\omega_0}
    \\
    = \frac{\omega_0 (t'- \epsilon)}{s}
\end{multline}

\noindent with $t' = t-\frac{z}{c}-\frac{r^2}{2cz}$ and $\epsilon = \frac{r'^2}{2c}\left(\frac{1}{z}-\frac{1}{f}\right)-\frac{\mathbf{r}\cdot\mathbf{r'}}{c z}$. Now, we rearrange the integral so that they are in the exponential

\begin{equation}
    E(\mathbf{r},t,z) = \frac{\omega_0 (s+1)}{2\pi i c z s}\,\int_{\mathbf{r}'}A(\bm r')\,e^{-(s+2) \ln\left(1+iT\right)}\,d\mathbf{r}'
\end{equation}

\noindent and proceed with the Taylor expansion of the argument in the exponential around $T=\frac{\omega_0 t'}{s}$

\begin{multline}
    E(\mathbf{r},t,z) = \frac{\omega_0 (s+1)}{2\pi i c z s}\int_{x,y}A(\bm r')\,\times
    \\
    \exp\!\Big[-(s+2)\ln\!\Big(1+i\frac{\omega_0 t'}{s}\Big)
    +i\frac{\omega_0(s+2)}{s+i\omega_0 t'}\epsilon
    +\mathcal O\big[\epsilon^2\big]\Big]\,dx'\,dy'
\end{multline}

\noindent to obtain all the possible information about the temporal shape, which is primarily encoded in the first term of the expansion. The second order term contains $\epsilon^2$, which is made up of fourth order products in $(\mathbf{r},\mathbf{r}')$, which we cannot calculate. In order to be able to ignore those higher-order terms, we must assume that $\epsilon$ is small, which can only be done at the focus $z=f$, and in its surroundings. At that plane $z=f$, including only the linear term in the expansion and normalizing we find

\begin{multline}
    E(\bm \rho,t,f)\approx
    \frac{\omega_0w_i^2 (s+1)s^{(s+1)}}{2\pi i cf \left(s+i\omega_0 t'\right)^{(s+2)}}
     \times
    \\
    \int_{\bm\rho'} A(\bm\rho')\,
    \exp\!\left[\frac{-i(s+2)}{(s+i\omega_0t')}\left(2\,\boldsymbol{\rho}\!\cdot\!\bm \rho'\right)\right]\,d\bm\rho'
    \\
    =\Theta\int_{\bm\rho'} A(\bm\rho')\,
    \exp\!\left[-i\left(2\,\Lambda_0\,\boldsymbol{\rho}\!\cdot\!\bm \rho'\right)\right]\,d\bm\rho'
\end{multline}

\noindent with $\Theta = \frac{\omega_0w_i^2 (s+1)}{2\pi i s cf \left(1+i\omega_0 t'/s\right)^{(s+2)}}$, and $\Lambda_0 = \frac{(s+2)}{(s+i\omega_0t')}$. This is exactly the same as the solution for the non-pulsed profile at the waist, with $\bm\rho$ simply scaled by the space-time factor $\Lambda_0$.

This is an accurate form of the Fresnel integral for short, ultrashort, and few-cycle pulses. Although the approximation that produces this scaled version is increasingly less accurate at large $\rho$, this still allows us to learn a lot about the nature of singularities as demonstrated in the main text.

\end{document}